\UseRawInputEncoding
\documentclass[final,5p,times,twocolumn]{elsarticle}
\usepackage[linesnumbered,ruled,vlined]{algorithm2e}
\usepackage{booktabs,tabularx,array}
\usepackage{multirow}
\usepackage{subfigure}
\usepackage{epstopdf}
\usepackage{amssymb}
\usepackage{amsmath}
\usepackage{amsfonts}
\usepackage{bm}
\usepackage[table]{xcolor}

\usepackage[hidelinks]{hyperref}
\usepackage{float}

\begin{document}

\begin{frontmatter}

\title{Event-Driven Operation Optimization of Off-Grid Hydrogen-Enabled Building Energy Systems from Natural-Language Announcements: An Agentic AI Framework}

\author[label1]{Hongwei Hu}
\ead{2025050407@njupt.edu.cn}
\author[label1]{Liang Yu\corref{cor1}}
\ead{liang.yu@njupt.edu.cn}
\author[label2]{Dong Yue}
\ead{medongy@vip.163.com}

\cortext[cor1]{Corresponding author: Liang Yu}
\address[label1]{College of Automation, Nanjing University of Posts and Telecommunications, Nanjing 210023, China}
\address[label2]{The Institute of Advanced Technology for Carbon Neutrality, Nanjing University of Posts and Telecommunications, Nanjing 210023, China}

\begin{abstract}
Hydrogen-enabled building energy systems (HBESs) offer a pathway to zero-carbon building operation. However, when operators announce events in unstructured natural language, their effects on energy demand and operating limits are difficult to quantify for off-grid HBES dispatch. To address this challenge, we formulate the event-driven operation optimization of an off-grid HBES system as a stochastic multi-energy scheduling problem that incorporates event-specific load adjustments and operating limits. Then, we propose a method for solving this problem based on multiple artificial intelligence agent coordination framework. Specifically, the orchestrator in the framework retrieves parameters for similar events from a case-based memory module. For new events, it invokes three domain-specific agents based on large language models to infer the parameters. After verifying that these parameters satisfy physical limits, the orchestrator combines them with baseline forecasts from a prediction agent. Using these inputs, the dispatch agent applies event-adaptive model predictive control, extending the prediction horizon as needed to anticipate scheduled events and updating dispatch decisions based on measured system states. Simulation results under two events (i.e., an evening gathering and a compound disruption involving heat pump maintenance and a hydrogen price increase) show the effectiveness of the proposed method.
\end{abstract}


\end{frontmatter}

\section{Introduction}\label{sec:intro}

Buildings account for approximately 30\% of global energy use and 26\%--28\% of energy-related carbon emissions~\cite{gabc2020status,iea2022buildings}. Efforts to reduce these emissions have prompted interest in hydrogen-enabled building energy systems (HBESs), which can store energy from surplus photovoltaic (PV) generation as hydrogen for later use~\cite{endo2019zero,guo2022offgrid,sun2022comfort,chen2025reliability}. In an HBES, surplus PV electricity can power an electrolyzer to produce hydrogen or a heat pump to charge a thermal storage tank. This allocation affects the energy available to meet later loads because stored hydrogen can supply a fuel cell for electricity and heat, whereas stored heat can serve the heating load directly. To coordinate these resources, an energy management system (EMS) monitors equipment outputs and storage levels and sends operating setpoints to the devices. This coupling between the EMS at the cyber layer and the electrical, thermal, and hydrogen subsystems at the physical layer makes the HBES a cyber-physical energy system~\cite{GuanCPES2025}. Within the EMS, operation optimization is the decision-making function that uses plant measurements and forecasts of PV output and building loads to schedule equipment operation, storage use, and hydrogen purchases. Coordinating these decisions over time can reduce operating costs and improve the reliability of electricity and heat supply~\cite{chen2025reliability,yu2026risk}. These potential benefits motivate the development of advanced operation optimization methods for HBESs.

Existing research on hydrogen-enabled multi-energy systems covers both system planning~\cite{liu2021optimal} and operation optimization~\cite{manco2024mes}. For economic operation, Mehrjerdi \emph{et~al.} coordinated multiple energy carriers in a zero-energy building under variations in renewable generation and load~\cite{mehrjerdi2021zero}. In systems with coupled storage, Dong \emph{et~al.} used stochastic mixed-integer linear programming (MILP) to coordinate hydrogen and water storage~\cite{dong2022optimal} and subsequently incorporated building thermal dynamics into HBES dispatch~\cite{dong2024thermal}. Guo \emph{et~al.} considered coordination over longer periods by linking seasonal and daily schedules for hybrid storage~\cite{guo2024optimal}. To manage uncertainty in long-term operation, Yu \emph{et~al.} combined multi-agent deep reinforcement learning with Lyapunov optimization to minimize expected HBES operating costs~\cite{yu2023joint}. Related learning methods have also been applied to building clusters and integrated energy systems~\cite{fan2024multi,zhang2025optimization}. In off-grid buildings, uncertainty in generation and demand also affects supply reliability because electricity cannot be imported to cover a shortfall. Chen \emph{et~al.} addressed this issue by accounting for load shedding and occupant comfort in off-grid HBES dispatch~\cite{chen2025reliability}, while Yu \emph{et~al.} considered load priorities when scheduling an HBES under extreme weather~\cite{yu2026risk}. Resilience reviews and stochastic scheduling studies have likewise examined disruptions in hydrogen-integrated energy systems~\cite{yu2026resilience,langeroudi2021risk,liu2024stochastic,chen2024risk}. In the scheduling models discussed above, a disruption enters the problem through numerical inputs such as a change in load or a limit on equipment output. In practice, however, the first indication of a disruption may be an operator's announcement. For example, a maintenance notice may identify the heat pump and the outage period. To prepare for the outage, the EMS must represent the loss of heating capacity over that period and determine how much heat to store beforehand. Large language models (LLMs) offer a means of interpreting such notices. Their applications in smart grids and digital twins have been reviewed~\cite{shi2024llmgrid,antonesi2025llm,HasanCPES2026}, and building applications include automated energy modeling~\cite{jiang2024eplus,zhang2024advancing,zhang2025agentic} and energy management~\cite{zhang2025leveraging,YangCPES2026}. For a cyber-physical HBES, an open question is how the EMS can translate an operator's announcement into time-varying load adjustments and operating limits for dispatch while respecting the constraints of the physical plant.

To address this gap, we investigate the operation optimization of an off-grid HBES in which operators announce upcoming events in natural language. Specifically, we formulate a stochastic multi-energy scheduling problem that incorporates event-specific load adjustments, thermal comfort bounds, equipment availability, and hydrogen procurement and reserve limits. The objective is to minimize expected operating costs subject to the resulting bounds, energy balances, and equipment constraints. Solving this problem requires both an interpretation of the announcement and enough time to prepare for its physical consequences. For example, MILP scheduling~\cite{dong2022optimal,mehrjerdi2021zero} and model predictive control (MPC)~\cite{yamashita2021two,oldewurtel2012mpc} require numerical inputs, whereas estimates inferred by an LLM may be physically inconsistent~\cite{ji2023hallucination}. Even with accurate inputs, a short, fixed MPC horizon can leave too little time to accumulate heat or hydrogen before an event. To address these difficulties, we propose \textbf{HBESdex}, an agentic artificial intelligence (AI) framework for the EMS that links event interpretation to constrained dispatch. For a recurring event, the Orchestrator retrieves validated parameters from a case-based Memory Module. For a new event, the Electrical, Thermal, and Hydrogen Expert Agents infer its effects, which the Orchestrator checks against physical limits. The Orchestrator combines the resulting parameters with baseline forecasts from the Prediction Agent. Given these inputs, the Dispatch Agent extends the MPC horizon as needed to prepare for the announced event and updates dispatch as new plant measurements become available.

The main contributions of this paper are as follows.
\begin{enumerate}
  \item We formulate an operator-centric scheduling problem for an off-grid cyber-physical HBES. The formulation represents an announced event through changes in demand and operating limits over the affected periods. These changes link the operator's notice to decisions on electricity and heat supply, hydrogen procurement, and storage use within a common set of physical constraints.
  \item We develop HBESdex to solve the scheduling problem online based on an agentic-AI framework. Specifically, under the coordination of the orchestrator, electrical, thermal, and hydrogen expert agents are invoked to infer the effects of the announced event. These effects are then combined with baseline forecasts from the prediction agent and fed into the dispatch agent, which executes receding-horizon MPC over an event-adaptive lookahead window.
  \item We evaluate the performance of HBESdex in simulations of an evening gathering and a compound event involving heat pump maintenance and a hydrogen price increase. When zero LLM estimation errors are considered, HBESdex serves all loads in both cases. In the compound case it reduces daily operating cost from $425.73$ to $46.41~\mathrm{kRMB}$ relative to conventional MPC, a reduction of $89.1\%$. In the recurring-event test, retrieval reduces event handling time from $9.0$ to $0.18~\mathrm{s}$. In the compound-event sensitivity tests, all demand is served for the tested estimation errors from $-20\%$ to $0\%$, and multi-energy supply reliability reaches $99.8\%$ and $99.6\%$ at $+10\%$ and $+20\%$ errors, respectively.
\end{enumerate}

The remainder of the paper is organized as follows. Section~\ref{sec:model} describes the cyber and physical layers of the HBES and formulates the event-driven scheduling problem. Section~\ref{sec:architecture} presents HBESdex and its event interpretation and dispatch procedures. Section~\ref{sec:experiments} evaluates the method under the two operating events and examines its sensitivity to estimation errors. Finally, Section~\ref{sec:conclusion} summarizes the findings.

\section{Cyber-Physical HBES Model and Problem Formulation}\label{sec:model}
\begin{figure}[htb]
  \centering
  \includegraphics[scale=0.24]{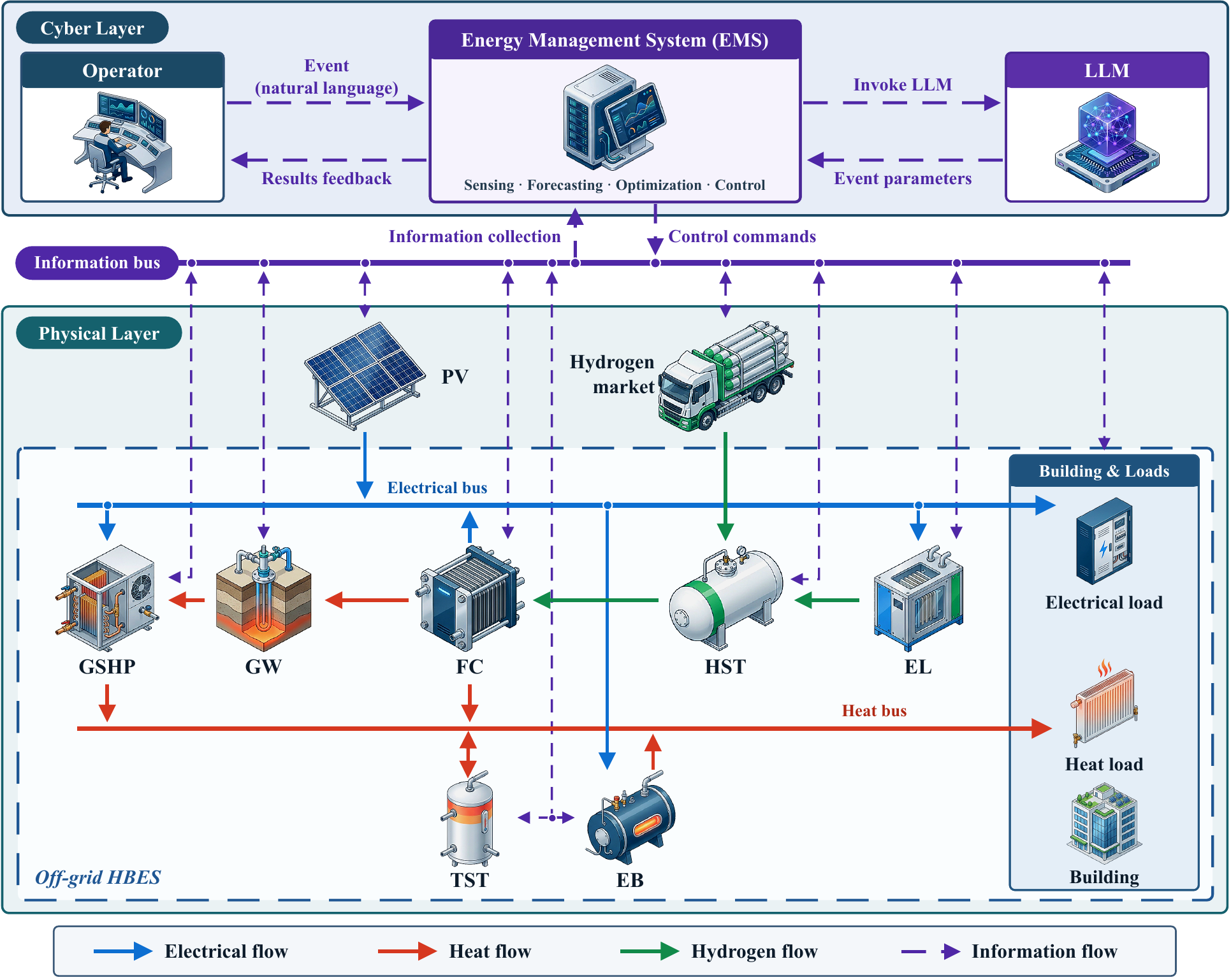}
  \caption{Architecture of the off-grid cyber-physical HBES. Dashed arrows denote information flows and solid arrows denote electrical, thermal, and hydrogen flows.}
  \label{fig:hbes_architecture}
\end{figure}

Fig.~\ref{fig:hbes_architecture} shows the off-grid cyber-physical HBES studied in this paper. At the cyber layer, the operator sends natural-language event announcements to the EMS and receives dispatch results. When a new event is announced, the EMS uses LLMs to infer its effects on demand and operating limits and checks the inferred parameters against physical limits. The operation optimization function of the EMS uses these parameters, forecasts of PV generation and building loads, and measured plant states to schedule energy conversion, storage, and hydrogen purchases. The information bus connects the EMS to the physical layer. It carries measurements such as hydrogen inventory and stored thermal energy to the EMS and transmits equipment setpoints back to the plant. The resulting changes in plant state inform the next dispatch decision.

At the physical layer, a photovoltaic (PV) array and a fuel cell (FC) supply the electrical bus. Electricity from this bus serves the building load and powers the electrolyzer (EL), ground-source heat pump (GSHP), and electric boiler (EB). The EL produces hydrogen for the hydrogen storage tank (HST), which also receives hydrogen purchased from the market and supplies the FC for combined electricity and heat production. The GSHP, EB, and heat recovered from the FC supply the heating load, while the thermal storage tank (TST) shifts heat supply between periods. The geothermal well (GW) supplies heat to the GSHP and can store heat recovered from the FC. Because the HBES operates off-grid, it exchanges no electricity with the main grid and curtails PV generation that cannot be used locally.

The dispatch time step is denoted by $\Delta\tau$ over the scheduling horizon $\mathcal{T}=\{1,\ldots,T\}$. Throughout the formulation, power variables denoted by $P$, $H$, and $L$ are measured in $\text{kW}$, thermal energy quantities denoted by $Q$, $S^{\mathrm{H}}$, and $S^{\mathrm{gw}}$ are measured in $\text{kWh}$, and hydrogen mass quantities denoted by $M$, $B$, and $S^{\mathrm{H_2}}$ are measured in $\text{kg}$; accordingly, power variables are multiplied by $\Delta\tau$ when entering energy-balance equations.

\subsection{PV Generation Model}
Let $P_t^{\mathrm{pv,\max}}$ and $P_t^{\mathrm{pv}}$ denote the maximum available and actually utilized PV power at time slot $t$, respectively, and let $P_t^{\mathrm{curt}}$ denote the curtailed PV power. The PV operating limit and curtailed power are given by
\begin{gather}
  0 \le P_t^{\mathrm{pv}} \le P_t^{\mathrm{pv,\max}},\quad \forall t\in\mathcal{T},
  \label{eq:pv_output}\\
  P_t^{\mathrm{curt}} = P_t^{\mathrm{pv,\max}} - P_t^{\mathrm{pv}},\quad \forall t\in\mathcal{T}.
  \label{eq:pv_curt}
\end{gather}

\subsection{EB Model}
Let $P_t^{\mathrm{eb}}$ and $Q_t^{\mathrm{eb}}$ denote the electrical input power and thermal energy output of the EB at slot $t$, respectively. Moreover, let $\eta^{\mathrm{eb}}$ and $P^{\mathrm{eb,\max}}$ denote the thermal conversion efficiency and rated electrical power of the EB. The operating limit and thermal output of the EB are expressed as
\begin{gather}
0 \le P_t^{\mathrm{eb}} \le P^{\mathrm{eb,\max}},\quad \forall t\in\mathcal{T},
\label{eq:eb_limit}\\
Q_t^{\mathrm{eb}} = \eta^{\mathrm{eb}}P_t^{\mathrm{eb}}\Delta\tau,\quad \forall t\in\mathcal{T}.
\label{eq:eb_heat}
\end{gather}

\subsection{GSHP Model}
Let $P_t^{\mathrm{hp}}$ and $Q_t^{\mathrm{hp}}$ denote the electrical input power and thermal energy output of the GSHP at slot $t$, respectively. In addition, let $\beta^{\mathrm{hp}} > 1$ denote the heating coefficient of performance, $P^{\mathrm{hp,\max}}$ denote the rated electrical input capacity, and $\bar{P}_t^{\mathrm{hp}}$ denote the available electrical input capacity at slot $t$ satisfying $0 \le \bar{P}_t^{\mathrm{hp}} \le P^{\mathrm{hp,\max}}$. The operating constraint and thermal output of the GSHP are given by
\begin{gather}
0 \le P_t^{\mathrm{hp}} \le \bar P_t^{\mathrm{hp}},\quad \forall t\in\mathcal{T},
\label{eq:hp_limit}\\
Q_t^{\mathrm{hp}} = \beta^{\mathrm{hp}}P_t^{\mathrm{hp}}\Delta\tau,\quad \forall t\in\mathcal{T}.
\label{eq:hp_heat}
\end{gather}

\subsection{EL and FC Model}
The EL converts electricity into hydrogen, whereas the FC consumes hydrogen to co-generate electricity and heat. Let $P_t^{\mathrm{el}}$ and $P_t^{\mathrm{fc}}$ denote the electrical input power of the EL and electrical output power of the FC at slot $t$, respectively, and let $P^{\mathrm{el,\max}}$ and $P^{\mathrm{fc,\max}}$ denote their rated power capacities. Their operating limits are given by
\begin{gather}
0 \le P_t^{\mathrm{el}} \le P^{\mathrm{el,\max}},\quad \forall t\in\mathcal{T},
\label{eq:el_limit}\\
0 \le P_t^{\mathrm{fc}} \le P^{\mathrm{fc,\max}},\quad \forall t\in\mathcal{T}.
\label{eq:fc_limit}
\end{gather}

Let $M_t^{\mathrm{el}}$ and $M_t^{\mathrm{fc}}$ denote the hydrogen mass produced by the EL and consumed by the FC at slot $t$, respectively, and let $e^{\mathrm{el}}$ and $e^{\mathrm{fc}}$ denote the specific electricity-to-hydrogen and hydrogen-to-electricity conversion coefficients. These mass conversion relationships are modeled as
\begin{gather}
M_t^{\mathrm{el}} = \frac{P_t^{\mathrm{el}}}{e^{\mathrm{el}}}\Delta\tau,\quad \forall t\in\mathcal{T},
\label{eq:el_h2}\\
M_t^{\mathrm{fc}} = \frac{P_t^{\mathrm{fc}}}{e^{\mathrm{fc}}}\Delta\tau,\quad \forall t\in\mathcal{T}.
\label{eq:fc_h2}
\end{gather}

Furthermore, let $Q_t^{\mathrm{fc}}$ denote the recoverable thermal energy from the FC, $\kappa^{\mathrm{h2e}}$ denote the heat-to-electricity ratio of the FC, and $\eta^{\mathrm{hr}}$ denote the thermal recovery efficiency. The thermal recovery relationship is expressed as
\begin{equation}
Q_t^{\mathrm{fc}}=\eta^{\mathrm{hr}}\kappa^{\mathrm{h2e}}P_t^{\mathrm{fc}}\Delta\tau,\quad \forall t\in\mathcal{T}.
\label{eq:fc_heat}
\end{equation}

To enforce mutual exclusion between the EL and FC, a binary indicator $z_t^{\mathrm{fc}}\in\{0,1\}$ is introduced, yielding
\begin{gather}
0 \le P_t^{\mathrm{fc}} \le P^{\mathrm{fc,\max}}z_t^{\mathrm{fc}},\quad \forall t\in\mathcal{T},
\label{eq:fc_bin}\\
0 \le P_t^{\mathrm{el}} \le P^{\mathrm{el,\max}}(1-z_t^{\mathrm{fc}}),\quad \forall t\in\mathcal{T}.
\label{eq:el_bin}
\end{gather}

In addition, let $P_{0}^{\mathrm{el}}$ and $P_{0}^{\mathrm{fc}}$ denote the initial power states of the EL and the FC, respectively. Let $R^{\mathrm{el}}$ and $R^{\mathrm{fc}}$ denote the maximum ramp rates of the EL and the FC, respectively. Then, EL and FC are subject to inter-slot ramping constraints as follows,
\begin{gather}
|P_t^{\mathrm{el}}-P_{t-1}^{\mathrm{el}}| \le R^{\mathrm{el}}\Delta\tau,\quad \forall t\in\mathcal{T},
\label{eq:ramp_el}\\
|P_t^{\mathrm{fc}}-P_{t-1}^{\mathrm{fc}}| \le R^{\mathrm{fc}}\Delta\tau,\quad \forall t\in\mathcal{T}.
\label{eq:ramp_fc}
\end{gather}

\subsection{Hydrogen Storage Model}
Let $S_t^{\mathrm{H_2}}$ denote the hydrogen inventory in the HST at the end of slot $t$, with initial inventory $S_{0}^{\mathrm{H_2}}=S_{\mathrm{init}}^{\mathrm{H_2}}$, and let $B_t$ denote the externally purchased hydrogen mass at slot $t$. Moreover, let $\bar{B}_t$ denote the hydrogen procurement limit bounded by the maximum capacity $B^{\max}$, let $\underline{S}_t^{\mathrm{H_2}}$ denote the safe hydrogen reserve threshold not below the minimum physical limit $S^{\min}$, let $s_t^{\mathrm{H_2}} \ge 0$ denote the reserve-deficit slack variable, and let $S^{\max}$ denote the rated tank capacity. The inventory dynamics and operational bounds are given by
\begin{gather}
S_t^{\mathrm{H_2}} = S_{t-1}^{\mathrm{H_2}} + B_t + M_t^{\mathrm{el}} - M_t^{\mathrm{fc}},\quad \forall t\in\mathcal{T},
\label{eq:h2_dyn}\\
0 \le B_t \le \bar{B}_t \le B^{\max},\quad \forall t\in\mathcal{T},
\label{eq:h2_buy}\\
S^{\min} \le \underline{S}_t^{\mathrm{H_2}} - s_t^{\mathrm{H_2}} \le S_t^{\mathrm{H_2}} \le S^{\max},\quad \forall t\in\mathcal{T}.
\label{eq:h2_bound}
\end{gather}

\subsection{Thermal Storage Model}
Let $S_t^{\mathrm{H}}$ be the thermal energy stored in the TST at the end of slot $t$, with initial value $S_{0}^{\mathrm{H}}=S_{\mathrm{init}}^{\mathrm{H}}$, and let $H_t^{\mathrm{ch}}$ and $H_t^{\mathrm{dis}}$ denote the charging and discharging thermal powers at slot $t$, respectively. Furthermore, let $\eta^{\mathrm{ch}}$ denote the charging efficiency, $S^{\mathrm{H,\max}}$ denote the storage capacity, $H^{\max}$ denote the maximum charging and discharging power, and $z_t^{\mathrm{H}}\in\{0,1\}$ denote the binary charging indicator. Specifically, $z_t=0$ denotes the discharging mode, while $z_t=1$ denotes the charging mode. Given the above definitions, the TST dynamics and operating limits are modeled by
\begin{gather}
S_t^{\mathrm{H}} = S_{t-1}^{\mathrm{H}} + \big(\eta^{\mathrm{ch}}H_t^{\mathrm{ch}}-H_t^{\mathrm{dis}}/\eta^{\mathrm{dis}}\big)\Delta\tau,\quad \forall t\in\mathcal{T},
\label{eq:tst_dyn}\\
0 \le S_t^{\mathrm{H}} \le S^{\mathrm{H,\max}},\quad \forall t\in\mathcal{T},
\label{eq:tst_bound}\\
0 \le H_t^{\mathrm{ch}} \le H^{\max}z_t^{\mathrm{H}},\quad \forall t\in\mathcal{T},
\label{eq:tst_ch}\\
0 \le H_t^{\mathrm{dis}} \le H^{\max}(1-z_t^{\mathrm{H}}),\quad \forall t\in\mathcal{T}.
\label{eq:tst_dis}
\end{gather}

\subsection{GW Model}
Whereas the EB converts electricity directly into heat, the GSHP extracts thermal energy from the GW in addition to consuming electricity, and the GW can also store recovered FC heat for subsequent utilization. Let $S_t^{\mathrm{gw}}$ denote the thermal energy stored in the GW at the end of slot $t$, with initial energy $S_{0}^{\mathrm{gw}} = S_{\mathrm{init}}^{\mathrm{gw}}$ and storage capacity $S^{\mathrm{gw,\max}}$. Moreover, let $Q_t^{\mathrm{inj}}$ denote the recovered FC thermal energy injected into the GW at slot $t$, and let $z_t^{\mathrm{gw}} \in \{0, 1\}$ denote the binary operating-mode indicator that excludes simultaneous heat extraction by the GSHP and heat injection into the GW. The extraction limit, operating-mode exclusion constraints, energy dynamics, and capacity bounds of the GW are modeled as
\begin{gather}
(\beta^{\mathrm{hp}} - 1)P_t^{\mathrm{hp}}\Delta\tau \le S_{t-1}^{\mathrm{gw}},\quad \forall t\in\mathcal{T},
\label{eq:gw_extract}\\
0 \le P_t^{\mathrm{hp}} \le \bar{P}_t^{\mathrm{hp}}z_t^{\mathrm{gw}},\quad \forall t\in\mathcal{T},
\label{eq:gw_hp_bin}\\
0 \le Q_t^{\mathrm{inj}} \le Q_t^{\mathrm{fc}},\quad \forall t\in\mathcal{T},
\label{eq:gw_inj_fc}\\
0 \le Q_t^{\mathrm{inj}} \le \eta^{\mathrm{hr}}\kappa^{\mathrm{h2e}}P^{\mathrm{fc,\max}}\Delta\tau(1-z_t^{\mathrm{gw}}),\quad \forall t\in\mathcal{T},
\label{eq:gw_inj_bin}\\
S_t^{\mathrm{gw}} = S_{t-1}^{\mathrm{gw}} - Q_t^{\mathrm{hp}}\left(1 - \frac{1}{\beta^{\mathrm{hp}}}\right) + Q_t^{\mathrm{inj}},\quad \forall t\in\mathcal{T},
\label{eq:gw_dyn}\\
0 \le S_t^{\mathrm{gw}} \le S^{\mathrm{gw,\max}},\quad \forall t\in\mathcal{T},
\label{eq:gw_bound}
\end{gather}
where equation~\eqref{eq:gw_extract} states that the thermal energy extracted by the GSHP during slot $t$ cannot exceed the energy stored in the GW at the beginning of that slot. Equation~\eqref{eq:gw_hp_bin} permits the GSHP to operate only in extraction mode ($z_t^{\mathrm{gw}}=1$) and bounds its electrical input by the available capacity $\bar{P}_t^{\mathrm{hp}}$. Equation~\eqref{eq:gw_inj_fc} limits the thermal energy injected into the GW to the heat recovered from the FC during the same slot. Equation~\eqref{eq:gw_inj_bin} allows injection only when $z_t^{\mathrm{gw}}=0$ and caps it at the heat recoverable from the FC at rated output over one slot. Together, these mode constraints prevent simultaneous heat extraction and injection. Equation~\eqref{eq:gw_dyn} updates the stored thermal energy by subtracting the heat extracted by the GSHP and adding the recovered FC heat injected into the GW. Finally, equation~\eqref{eq:gw_bound} keeps the stored thermal energy between zero and the GW storage capacity.

\subsection{Coupled Energy Balances}\label{sec:energy_balance}
Let $L_t^{\mathrm{E}}$ denote the electrical load and $L_t^{\mathrm{E,cut}}$ denote the electrical load shedding invoked only when supply is insufficient. The electrical power balance and load shedding limit at slot $t$ are given by
\begin{gather}
P_t^{\mathrm{pv}}+P_t^{\mathrm{fc}}
= \left(L_t^{\mathrm{E}} - L_t^{\mathrm{E,cut}}\right) + P_t^{\mathrm{el}} + P_t^{\mathrm{eb}} + P_t^{\mathrm{hp}}, \quad \forall t\in\mathcal{T},
\label{eq:electric_balance}\\
0 \le L_t^{\mathrm{E,cut}} \le L_t^{\mathrm{E}}, \quad \forall t\in\mathcal{T}.
\label{eq:elec_shed_bound}
\end{gather}

Similarly, let $L_t^{\mathrm{H}}$ denote the heating load at slot $t$, $Q_t^{\mathrm{curt}} \ge 0$ denote the curtailed surplus heat at slot $t$, $\delta_t^{\mathrm{H}}$ denote the authorized thermal comfort relaxation within the allowable indoor temperature band bounded by $\bar{\delta}_t^{\mathrm{H}} \ge 0$, and $L_t^{\mathrm{H,cut}}$ denote the involuntary thermal load shedding beyond the comfort band at slot $t$. Then, the thermal energy balance and reduction bounds at slot $t$ are expressed by
\begin{gather}
  \begin{gathered}
    Q_t^{\mathrm{eb}} + Q_t^{\mathrm{hp}} + Q_t^{\mathrm{fc}} + H_t^{\mathrm{dis}}\Delta\tau
    = \left(L_t^{\mathrm{H}} - \delta_t^{\mathrm{H}} - L_t^{\mathrm{H,cut}}\right)\Delta\tau \\+ H_t^{\mathrm{ch}}\Delta\tau + Q_t^{\mathrm{inj}} + Q_t^{\mathrm{curt}}, \quad \forall t\in\mathcal{T},
  \end{gathered}
  \label{eq:thermal_balance}\\
  0 \le \delta_t^{\mathrm{H}} \le \bar{\delta}_t^{\mathrm{H}},\quad \forall t\in\mathcal{T},
  \label{eq:thermal_comfort_bound}\\
  0 \le L_t^{\mathrm{H,cut}} \le L_t^{\mathrm{H}} - \delta_t^{\mathrm{H}},\quad \forall t\in\mathcal{T},
  \label{eq:heat_cut_bound}
\end{gather}
where both \(L_t^{\mathrm{E,cut}}\) and \(L_t^{\mathrm{H,cut}}\) are assigned large penalty coefficients in the objective function so that involuntary load shedding is activated only when physical supply capacity is insufficient, whereas \(\delta_t^{\mathrm{H}}\) incurs no shedding penalty since slightly relaxing the indoor heating setpoint by $1\text{--}2\,^\circ\mathrm{C}$ within acceptable comfort limits substantially reduces heating energy demand without compromising occupant thermal comfort~\cite{hoyt2015extending}.

\subsection{Operation Cost Model}\label{sec:cost_model}
Let \(C_t\) denote the total operation cost of the HBES at slot \(t\), which comprises the hydrogen purchasing cost \(C_{1,t}\), the equipment operation and maintenance cost \(C_{2,t}\), the PV curtailment penalty \(C_{3,t}\), and the emergency penalty \(C_{4,t}\) associated with unserved loads and hydrogen reserve deficits. Furthermore, let \(c_t^{\mathrm{H_2}}\) denote the hydrogen purchase price at slot \(t\), let \(c^{\mathrm{pv}}\), \(c^{\mathrm{fc}}\), \(c^{\mathrm{el}}\), \(c^{\mathrm{eb}}\), \(c^{\mathrm{hp}}\), and \(c^{\mathrm{hs}}\) denote the unit operation and maintenance cost coefficients of the PV array, FC, EL, EB, GSHP, and TST, respectively. Let \(c^{\mathrm{curt}}\) denote the PV curtailment penalty coefficient, and let \(c^{\mathrm{E,cut}}\), \(c^{\mathrm{H,cut}}\), and \(c^{\mathrm{H_2,sl}}\) denote the penalty coefficients for electrical load shedding, thermal load shedding, and hydrogen reserve-floor violations, respectively. The above mentioned cost terms are formulated by
\begin{gather}
C_t = \sum_{i=1}^{4} C_{i,t}, \quad \forall t \in \mathcal{T}, \label{eq:total_slot_cost} \\
C_{1,t} = c_t^{\mathrm{H_2}} B_t, \label{eq:cost_c1} \\
\begin{gathered}
C_{2,t} = \Big(c^{\mathrm{pv}}P_t^{\mathrm{pv}} + c^{\mathrm{fc}}P_t^{\mathrm{fc}} + c^{\mathrm{el}}P_t^{\mathrm{el}} + c^{\mathrm{eb}}P_t^{\mathrm{eb}} + c^{\mathrm{hp}}P_t^{\mathrm{hp}} \\
+ c^{\mathrm{hs}}\big(\eta^{\mathrm{ch}}H_t^{\mathrm{ch}}+H_t^{\mathrm{dis}}\big)\Big)\Delta\tau,
\end{gathered} \label{eq:cost_c2} \\
C_{3,t} = c^{\mathrm{curt}}P_t^{\mathrm{curt}}\Delta\tau, \label{eq:cost_c3} \\
C_{4,t} = \big(c^{\mathrm{E,cut}}L_t^{\mathrm{E,cut}} + c^{\mathrm{H,cut}}L_t^{\mathrm{H,cut}}\big)\Delta\tau + c^{\mathrm{H_2,sl}}s_t^{\mathrm{H_2}}. \label{eq:cost_c4}
\end{gather}

\subsection{Problem Formulation}\label{sec:problem_statement}
In practical operations, the HBES operator may issue an unstructured natural-language request $\omega$, such as an announcement of an upcoming gathering, equipment maintenance, or fuel supply notice, under system context $\mathcal{C}$. Let $\mathcal{P}$ denote the semantic-to-parameter mapping that takes the request $\omega$ and context $\mathcal{C}$ and returns the structured parameter set $\Theta^\star$. Specifically, let $\Delta L_t^{\mathrm{E}}$ and $\Delta L_t^{\mathrm{H}}$ denote the additive adjustments for electrical and thermal loads, respectively, and let $\mathcal{T}_{\mathrm{ev}} \subseteq \mathcal{T}$ denote the set of event-affected time slots. The structured parameter set $\Theta^\star$ is defined as
\begin{equation}
\begin{gathered}
\Theta^\star = \mathcal{P}(\omega, \mathcal{C}) = \Bigl\{\bigl\{\Delta L_t^{\mathrm{E}}, \, \Delta L_t^{\mathrm{H}}, \, \bar{\delta}_t^{\mathrm{H}}, \, \bar{P}_t^{\mathrm{hp}}, \, \bar{B}_t, \, \underline{S}_t^{\mathrm{H_2}}\bigr\}_{t\in\mathcal{T}}, \, \mathcal{T}_{\mathrm{ev}}\Bigr\}.
\end{gathered}
\label{eq:semantic_specification}
\end{equation}

Suppose that the baseline electrical and heating loads at slot $t$ are denoted by $L_t^{\mathrm{E,base}}$ and $L_t^{\mathrm{H,base}}$, respectively. The load adjustments $\Delta L_t^{\mathrm{E}}$ and $\Delta L_t^{\mathrm{H}}$ in $\Theta^\star$ are superimposed onto these baseline profiles to yield $L_t^{\mathrm{E}} = \max\{0, \, L_t^{\mathrm{E,base}} + \Delta L_t^{\mathrm{E}}\}$ and $L_t^{\mathrm{H}} = \max\{0, \, L_t^{\mathrm{H,base}} + \Delta L_t^{\mathrm{H}}\}$ in~\eqref{eq:electric_balance}--\eqref{eq:heat_cut_bound}, whereas $\bar{\delta}_t^{\mathrm{H}}$, $\bar{P}_t^{\mathrm{hp}}$, $\bar{B}_t$, and $\underline{S}_t^{\mathrm{H_2}}$ directly enter~\eqref{eq:hp_limit}, \eqref{eq:h2_buy}, \eqref{eq:h2_bound}, and~\eqref{eq:thermal_comfort_bound}. Based on the above models, the event-driven HBES operation optimization problem is formulated to minimize the expected total operation cost over the horizon $\mathcal{T}$ while satisfying all physical and semantically updated operational constraints. Let $\bm{u}_t = [P_t^{\mathrm{pv}}, P_t^{\mathrm{el}}, P_t^{\mathrm{fc}}, P_t^{\mathrm{eb}}, P_t^{\mathrm{hp}}, H_t^{\mathrm{ch}}, H_t^{\mathrm{dis}}, B_t, Q_t^{\mathrm{inj}}, Q_t^{\mathrm{curt}}, \delta_t^{\mathrm{H}}, L_t^{\mathrm{E,cut}}, \allowbreak L_t^{\mathrm{H,cut}}, s_t^{\mathrm{H_2}}, \bm{z}_t^{\mathsf{T}}]^{\mathsf{T}}$ denote the decision vector at slot $t$, where $\bm{z}_t = [z_t^{\mathrm{fc}}, z_t^{\mathrm{H}}, z_t^{\mathrm{gw}}]^{\mathsf{T}}$ collects the binary operating-mode indicators. The optimization problem is given by
\begin{equation}
\begin{aligned}
\textbf{(P1)} \quad \min_{\{\bm{u}_t\}_{t\in\mathcal{T}}} \quad & \mathbb{E}\left\{\sum_{t\in\mathcal{T}} C_t\right\} \\
\text{s.t.} \quad & \eqref{eq:pv_output}\text{--}\eqref{eq:heat_cut_bound}, \\
& \Theta^\star = \mathcal{P}(\omega, \mathcal{C}), \\
& L_t^c = \max\!\left\{0, L_t^{c,\mathrm{base}} + \Delta L_t^c\right\},~c\in\{\mathrm{E},\mathrm{H}\},
\end{aligned}
\label{eq:P1_original}
\end{equation}
where $C_t$ is defined by \eqref{eq:total_slot_cost}--\eqref{eq:cost_c4}. The four operational limits in $\Theta^\star$ directly affect the corresponding bounds in \eqref{eq:hp_limit}, \eqref{eq:h2_buy}, \eqref{eq:h2_bound}, and \eqref{eq:thermal_comfort_bound}. The expectation operator $\mathbb{E}\{\cdot\}$ is taken over the uncertainties in the baseline electrical and thermal loads $L_t^{\mathrm{E,base}}$ and $L_t^{\mathrm{H,base}}$, maximum PV output $P_t^{\mathrm{pv,\max}}$, and hydrogen price $c_t^{\mathrm{H_2}}$.

However, solving \textbf{P1} remains challenging due to the unstructured natural-language mapping $\mathcal{P}(\omega, \mathcal{C})$, multi-source uncertainties in baseline source-load trajectories, temporally coupled hydrogen and thermal storage dynamics, and binary constraints on mutually exclusive operating modes. To address these difficulties, a method is proposed in Section~\ref{sec:architecture}.

\section{The Proposed Operation Optimization Method}\label{sec:architecture}

\subsection{Framework Overview}
To solve problem \textbf{P1}, which couples unstructured natural-language announcements with uncertain source-load trajectories and physical operational constraints, a method termed \textbf{HBESdex} is proposed.

\begin{figure*}[htb]
  \centering
  \includegraphics[width=0.9\textwidth]{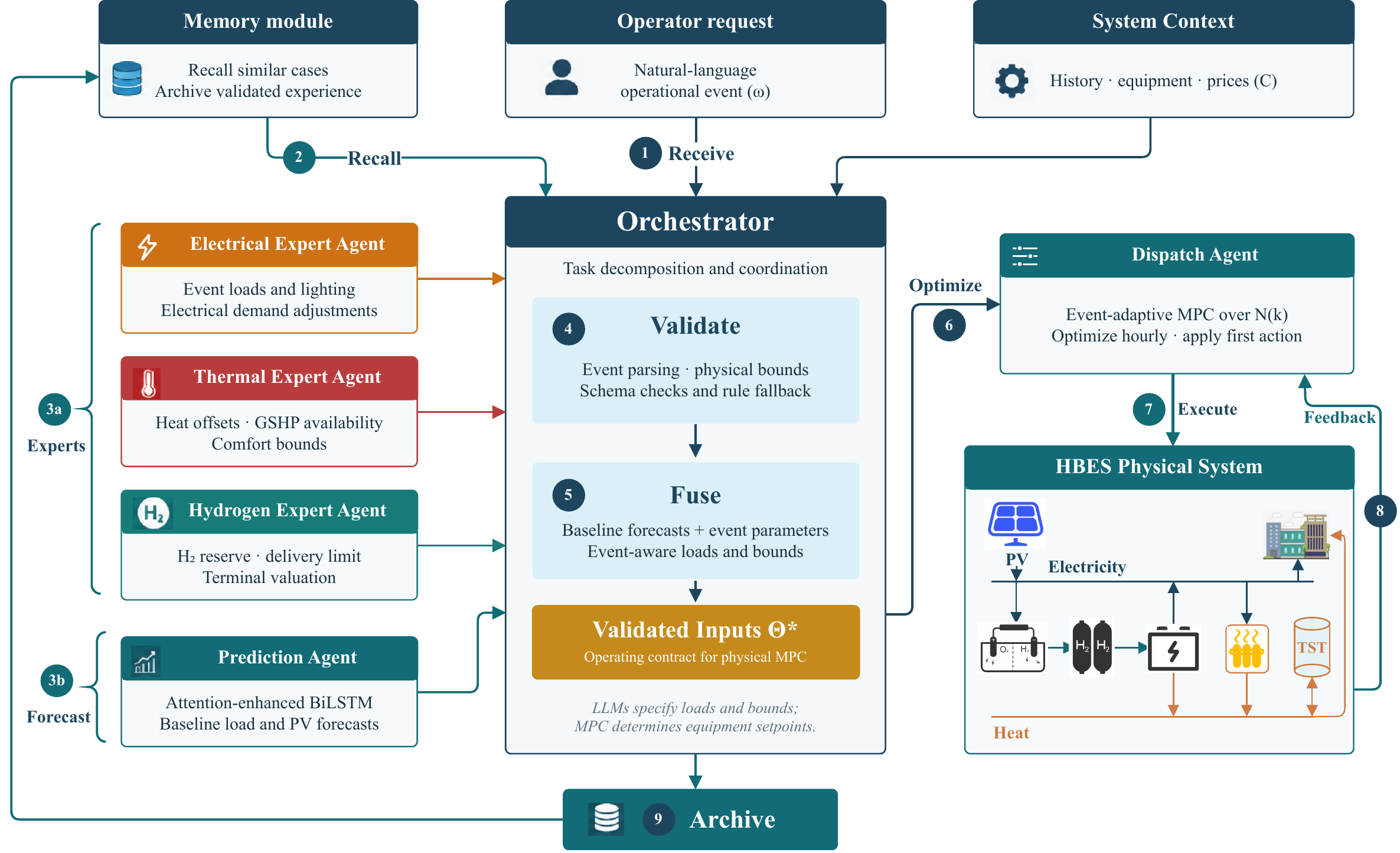}
  \caption{Overview of the proposed HBESdex architecture centered on the Orchestrator.}
  \label{fig:HBESdex_workflow}
\end{figure*}

Fig.~\ref{fig:HBESdex_workflow} illustrates the overall architecture of HBESdex. Centered on a cognitive Orchestrator, the proposed method coordinates semantic reasoning and receding-horizon physical optimization through a closed-loop multi-agent structure comprising the Memory Module, the Electrical, Thermal, and Hydrogen Expert Agents, the Prediction Agent, and the Dispatch Agent, with their operational responsibilities summarized as follows.

\begin{enumerate}
    \item \emph{Orchestrator and Memory Module.} Serving as the central coordinator for perception, task decomposition, boundary verification, and execution management, the Orchestrator receives the operator request $\omega$ under system context $\mathcal{C}$. It first queries the Memory Module to evaluate semantic similarity against historical cases. If a similar event is matched, its validated reasoning structure is retrieved for a warm start. Otherwise, multi-agent reasoning is initiated as a cold start.
    \item \emph{Domain Expert Agents.} Under the invocation of the Orchestrator, three specialized LLM agents decompose the cross-domain operational implications of $\omega$. Specifically, the Electrical Expert Agent infers electrical demand perturbations, the Thermal Expert Agent infers thermal load offsets, comfort relaxation limits, and heat pump capacity limits, and the Hydrogen Expert Agent determines dynamic reserve floors and procurement limits. Their outputs are audited by the Orchestrator against physical admissibility rules and merged into the parameter set $\Theta^\star$.
    \item \emph{Prediction Agent.} Invoked concurrently by the Orchestrator, the Prediction Agent employs an attention-enhanced bidirectional long short-term memory (BiLSTM) network to forecast baseline electrical load, thermal load, and PV profiles from historical measurements. The Orchestrator then fuses these baseline forecasts with the semantic parameter set $\Theta^\star$ to construct event-aware exogenous inputs.
    \item \emph{Dispatch Agent.} Driven by the Orchestrator at each dispatch slot, the Dispatch Agent executes receding-horizon MPC over an event-adaptive lookahead window spanning scheduled events. Only the first-step optimal action is applied to the HBES plant. Once the scheduling horizon concludes, the Orchestrator archives the parameter set, reasoning trace, and dispatch outcomes into the Memory Module.
\end{enumerate}

\subsection{Domain Expert Agents and Memory Mechanism}\label{sec:semantic_layer}
When an operator submits a natural-language request $\omega$, the Orchestrator first performs case-based retrieval in the Memory Module. Let $\mathcal{W}_{\mathrm{ch}}(\omega)$ and $\mathcal{W}_{\mathrm{kw}}(\omega)$ denote the normalized character set and extracted domain-keyword set of the incoming request, respectively, and let $\mathcal{W}_{\mathrm{ch}}(\omega_i)$ and $\mathcal{W}_{\mathrm{kw}}(\omega_i)$ denote those of the $i$-th historical case stored in memory. By combining character-level Dice similarity and keyword-level Jaccard similarity, the semantic similarity score $\mathrm{Sim}(\omega, \omega_i) \in [0, 1]$ is computed as
\begin{align}
\mathrm{Sim}(\omega, \omega_i) = 0.4\,\frac{2|\mathcal{W}_{\mathrm{ch}}(\omega) \cap \mathcal{W}_{\mathrm{ch}}(\omega_i)|}{|\mathcal{W}_{\mathrm{ch}}(\omega)| + |\mathcal{W}_{\mathrm{ch}}(\omega_i)|} \nonumber \\ + 0.6\,\frac{|\mathcal{W}_{\mathrm{kw}}(\omega) \cap \mathcal{W}_{\mathrm{kw}}(\omega_i)|}{|\mathcal{W}_{\mathrm{kw}}(\omega) \cup \mathcal{W}_{\mathrm{kw}}(\omega_i)|},
\label{eq:memory_sim}
\end{align}
where the keyword similarity term is set to zero if both $\mathcal{W}_{\mathrm{kw}}(\omega)$ and $\mathcal{W}_{\mathrm{kw}}(\omega_i)$ are empty.
Let $\tau_{\mathrm{mem}} \in (0, 1)$ denote a prescribed similarity threshold. If $\max_i \mathrm{Sim}(\omega, \omega_i) \ge \tau_{\mathrm{mem}}$, the Orchestrator retrieves the matched historical reasoning template to accelerate parameter synthesis. Otherwise, cold-start multi-agent decomposition is executed.

\begin{figure*}[htb]
  \centering
  \includegraphics[width=0.92\textwidth]{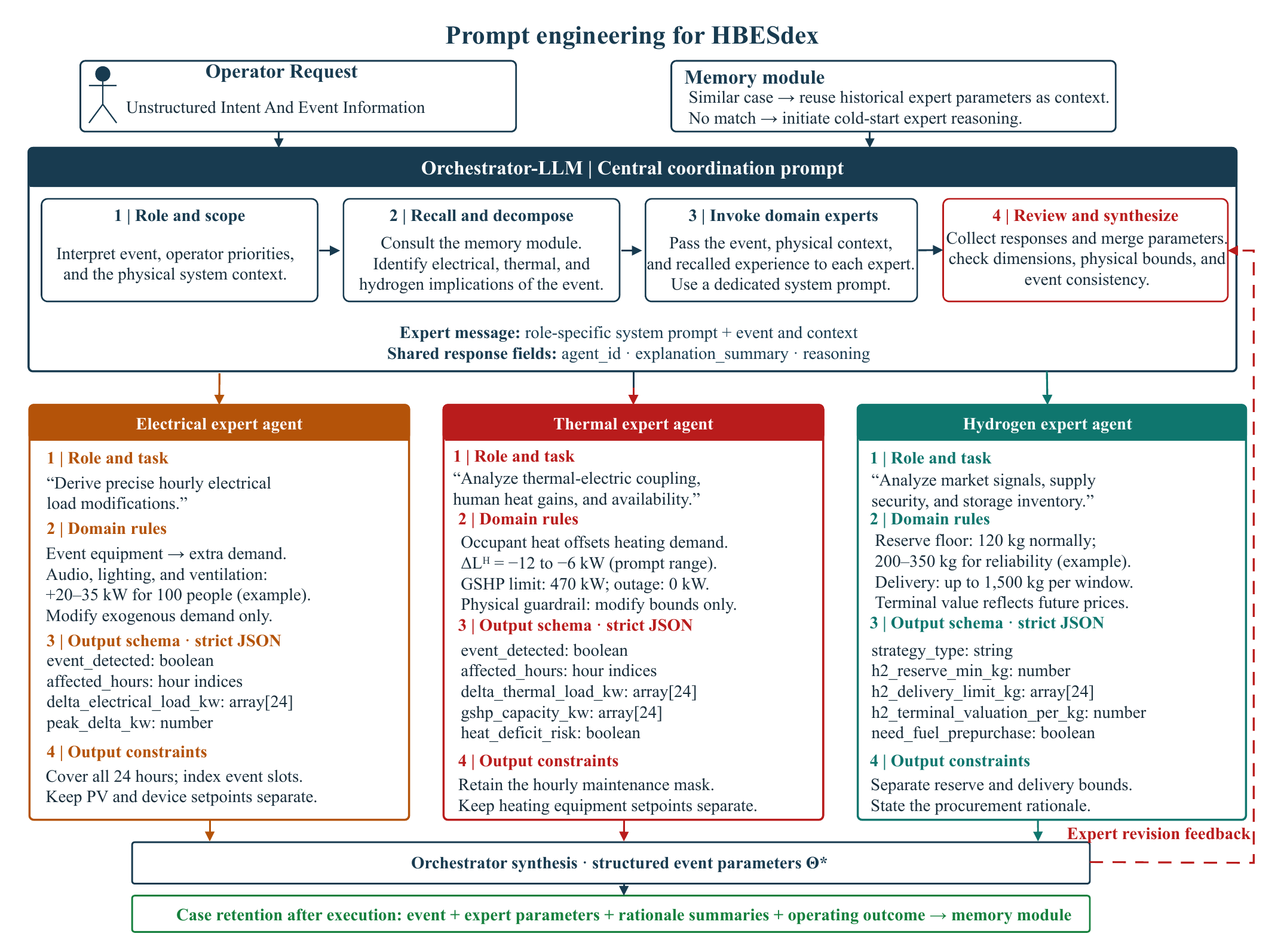}
  \caption{Role-specific prompts and Orchestrator-guided coordination among the Domain Expert Agents.}
  \label{fig:expert_prompts}
\end{figure*}

As depicted in Fig.~\ref{fig:expert_prompts}, the Orchestrator coordinates three domain-specialized LLM agents governed by role-specific system prompts to implement the mapping $\Theta^\star = \mathcal{P}(\omega, \mathcal{C})$. Specifically, the three expert agents operate as follows.
\begin{itemize}
  \item \textbf{Electrical Expert Agent.} This agent reads the occupant activities, temporary event equipment, and auxiliary appliance schedules described in $\omega$ to estimate the hourly electrical load perturbations $\Delta L_t^{\mathrm{E}}$ and the affected time slots $\mathcal{T}_{\mathrm{ev}}^{\mathrm{E}}$. The resulting electrical parameter subset is defined as
  \[
    \Theta_{\mathrm{E}}^\star = \Bigl\{\bigl\{\Delta L_t^{\mathrm{E}}\bigr\}_{t\in\mathcal{T}}, \, \mathcal{T}_{\mathrm{ev}}^{\mathrm{E}}\Bigr\}.
  \]
  \item \textbf{Thermal Expert Agent.} Focusing on indoor heat gains and equipment availability under system context $\mathcal{C}$, this agent quantifies the net thermal load offset $\Delta L_t^{\mathrm{H}}$, determines the available GSHP capacity $\bar{P}_t^{\mathrm{hp}}$ during maintenance or derating, sets the allowable thermal comfort relaxation bound $\bar{\delta}_t^{\mathrm{H}}$, and identifies the affected time slots $\mathcal{T}_{\mathrm{ev}}^{\mathrm{H}}$. Its output forms the following thermal parameter subset, i.e.,
  \[
    \Theta_{\mathrm{T}}^\star = \Bigl\{\bigl\{\Delta L_t^{\mathrm{H}}, \, \bar{\delta}_t^{\mathrm{H}}, \, \bar{P}_t^{\mathrm{hp}}\bigr\}_{t\in\mathcal{T}}, \, \mathcal{T}_{\mathrm{ev}}^{\mathrm{H}}\Bigr\}.
  \]
  \item \textbf{Hydrogen Expert Agent.} Concerned with fuel supply security and market tariffs, this agent evaluates external hydrogen price notices and multi-carrier reliability requirements to determine the dynamic safety reserve floor $\underline{S}_t^{\mathrm{H_2}}$ and procurement upper bound $\bar{B}_t$. Accordingly, it constructs the hydrogen parameter subset as follows,
  \[
    \Theta_{\mathrm{H_2}}^\star = \bigl\{\underline{S}_t^{\mathrm{H_2}}, \, \bar{B}_t\bigr\}_{t\in\mathcal{T}}.
  \]
\end{itemize}

Once the three agents return their structured responses, the Orchestrator audits each parameter against physical plant limits, namely $0 \le \bar{\delta}_t^{\mathrm{H}} \le \bar{\delta}^{\mathrm{H,\max}}$, $0 \le \bar{P}_t^{\mathrm{hp}} \le P^{\mathrm{hp,\max}}$, $0 \le \bar{B}_t \le B^{\max}$, and $S^{\min} \le \underline{S}_t^{\mathrm{H_2}} \le S^{\max}$, where $\bar{\delta}^{\mathrm{H,\max}}$ denotes the maximum allowable comfort relaxation limit. If an online LLM response violates physical range constraints, the Orchestrator projects the parameters onto the physically admissible set and combines the validated subsets with $\mathcal{T}_{\mathrm{ev}} = \mathcal{T}_{\mathrm{ev}}^{\mathrm{E}} \cup \mathcal{T}_{\mathrm{ev}}^{\mathrm{H}}$ to assemble the validated contract $\Theta^\star$ in~\eqref{eq:semantic_specification}. Because $\Theta^\star$ adjusts only exogenous load profiles and boundary parameters rather than low-level equipment setpoints, potential LLM hallucinations~\cite{ji2023hallucination} and deviations are prevented from directly affecting physical actuators.

\subsection{Prediction Agent and Semantic-Physical Parameter Fusion}\label{sec:prediction_fusion}

Concurrently with multi-agent semantic decomposition, the Orchestrator invokes the Prediction Agent to forecast the baseline operating trajectories over the scheduling horizon $\mathcal{T}$. For each energy channel $c \in \{\mathrm{E}, \mathrm{H}, \mathrm{pv}\}$, let $\bm{X}_c^{\mathrm{hist}} \in \mathbb{R}^{L_c \times D_c}$ denote the channel-specific historical feature matrix constructed over lookback length $L_c$ and feature dimension $D_c$, and let $\bm{X}^{\mathrm{hist}} = \{\bm{X}_c^{\mathrm{hist}}\}_{c\in\{\mathrm{E},\mathrm{H},\mathrm{pv}\}}$ collect these multi-channel inputs, which incorporate historical electrical load, heating demand, PV generation, astronomical solar geometry, and cyclic calendar encodings. Let $\bm{\vartheta}_{\mathrm{net}}$ denote the trained network parameters of the pre-trained attention-enhanced BiLSTM models $\mathcal{F}_{\mathrm{BiLSTM}}(\cdot; \bm{\vartheta}_{\mathrm{net}})$. The Prediction Agent generates the predicted baseline electrical load $\hat{L}_t^{\mathrm{E,base}}$, heating load $\hat{L}_t^{\mathrm{H,base}}$, and maximum available PV power $\hat{P}_t^{\mathrm{pv,\max}}$ according to
\begin{equation}
\left\{\hat{L}_t^{\mathrm{E,base}}, \, \hat{L}_t^{\mathrm{H,base}}, \, \hat{P}_t^{\mathrm{pv,\max}}\right\}_{t\in\mathcal{T}} = \mathcal{F}_{\mathrm{BiLSTM}}\!\left(\bm{X}^{\mathrm{hist}}; \, \bm{\vartheta}_{\mathrm{net}}\right).
\label{eq:bilstm_pred}
\end{equation}

Subsequently, the Orchestrator fuses the validated semantic parameter set $\Theta^\star$ with the baseline forecasts to construct the event-aware exogenous trajectories. Let $\hat{c}_t^{\mathrm{H_2}}$ denote the announced hydrogen purchase tariff profile. The fused electrical demand $L_t^{\mathrm{E},\star}$, thermal demand $L_t^{\mathrm{H},\star}$, available PV power $P_t^{\mathrm{pv,\max},\star}$, and hydrogen tariff $c_t^{\mathrm{H_2},\star}$ are computed as
\begin{gather}
  L_t^{\mathrm{E},\star} = \max\left\{0, \; \hat{L}_t^{\mathrm{E,base}} + \Delta L_t^{\mathrm{E}}\right\}, \quad \forall t \in \mathcal{T}, \label{eq:map_le} \\
  L_t^{\mathrm{H},\star} = \max\left\{0, \; \hat{L}_t^{\mathrm{H,base}} + \Delta L_t^{\mathrm{H}}\right\}, \quad \forall t \in \mathcal{T}, \label{eq:map_lh} \\
  P_t^{\mathrm{pv,\max},\star} = \hat{P}_t^{\mathrm{pv,\max}}, \quad c_t^{\mathrm{H_2},\star} = \hat{c}_t^{\mathrm{H_2}}, \quad \forall t \in \mathcal{T}, \label{eq:map_pv}
\end{gather}
where the $\max\{0, \cdot\}$ operator enforces the physical non-negativity of net energy demands.

\subsection{Dispatch Agent with Event-Adaptive Receding-Horizon MPC}\label{sec:intraday_execution}

To solve problem \textbf{P1} under real-time state feedback while proactively responding to scheduled events, the Dispatch Agent executes receding-horizon MPC at each dispatch slot $k \in \mathcal{T}$. In standard MPC formulations, the prediction horizon is held constant at a nominal length $N_{\mathrm{base}}$. Although computationally efficient, a fixed short horizon is myopic because events occurring beyond $k + N_{\mathrm{base}} - 1$ remain invisible to the controller until the horizon rolls into them, precluding anticipatory energy storage. Conversely, enforcing an invariant long horizon across all operational hours unnecessarily expands the MILP decision space and increases exposure to long-range forecast drift.

To address this trade-off, the Dispatch Agent implements an event-adaptive prediction horizon $N_k$ governed by the event window $\mathcal{T}_{\mathrm{ev}} \subseteq \mathcal{T}$, with nominal length $N_{\mathrm{base}}$ and maximum allowable length $N_{\max}$ satisfying $N_{\max} > N_{\mathrm{base}}$. Let $t_{\mathrm{end}} = \max \mathcal{T}_{\mathrm{ev}}$ denote the completion slot of the announced event, and $t_{\mathrm{end}} = 0$ when $\mathcal{T}_{\mathrm{ev}} = \emptyset$. Under routine conditions without active or pending events, $N_k$ remains at $N_{\mathrm{base}}$. Once an event is registered, the lookahead horizon dynamically expands to span from the current slot $k$ through $t_{\mathrm{end}}$, bounded by $N_{\max}$ and the remainder of the daily cycle $T - k + 1$. After the event concludes for $k > t_{\mathrm{end}}$, the horizon relaxes back to $N_{\mathrm{base}}$. Formally, $N_k$ is updated at each rolling step $k$ as
\begin{equation}
  \label{eq:adaptive_horizon}
  N_k =
  \begin{cases}
  \begin{gathered}
    \min\bigl\{N_{\max},\, T-k+1, \\
    \max\{N_{\mathrm{base}},\, t_{\mathrm{end}}-k+1\}\bigr\},
  \end{gathered}
  & \text{if } t_{\mathrm{end}}>0,\, k\le t_{\mathrm{end}}, \\[1ex]
  \min\{N_{\mathrm{base}},\, T-k+1\}, & \text{otherwise}.
  \end{cases}
\end{equation}
Extending $N_k$ over the event window exposes upcoming thermal or electrical deficits within the lookahead horizon, enabling the solver to convert surplus PV generation into stored heat $S_t^{\mathrm{H}}$ and green hydrogen $M_t^{\mathrm{el}}$ before scheduled equipment deratings or demand surges occur.

To solve the stochastic problem \textbf{P1} online, the Dispatch Agent adopts a certainty-equivalence receding-horizon formulation, substituting the event-aware forecast trajectories from \eqref{eq:map_le}--\eqref{eq:map_pv} for uncertain realizations and updating initial states with real-time measurements. Specifically, with initial system state $\bm{x}_0 = [S_0^{\mathrm{H_2}}, S_0^{\mathrm{H}}, S_0^{\mathrm{gw}}, P_0^{\mathrm{fc}}, P_0^{\mathrm{el}}]^{\mathsf{T}}$, the Dispatch Agent at slot $k$ samples the measured plant state $\bm{x}_{k-1} = [S_{k-1}^{\mathrm{H_2}}, S_{k-1}^{\mathrm{H}}, S_{k-1}^{\mathrm{gw}}, P_{k-1}^{\mathrm{fc}}, P_{k-1}^{\mathrm{el}}]^{\mathsf{T}}$ and replaces $L_{k+j}^{\mathrm{E}}$, $L_{k+j}^{\mathrm{H}}$, $P_{k+j}^{\mathrm{pv,\max}}$, and $c_{k+j}^{\mathrm{H_2}}$ in \eqref{eq:pv_output}--\eqref{eq:cost_c4} with $L_{k+j}^{\mathrm{E},\star}$, $L_{k+j}^{\mathrm{H},\star}$, $P_{k+j}^{\mathrm{pv,\max},\star}$, and $c_{k+j}^{\mathrm{H_2},\star}$, respectively, to formulate the deterministic receding-horizon optimization problem \textbf{P2} over the lookahead steps $j \in \{0, \ldots, N_k-1\}$ as
\begin{equation}
  \begin{aligned}
  \textbf{(P2)} \ \min_{\{\bm{u}_{k+j}\}_{j=0}^{N_k-1}} \ & \sum_{j=0}^{N_k-1} C_{k+j} \\
  \text{s.t.} \ & \eqref{eq:pv_output}\text{--}\eqref{eq:heat_cut_bound},~t = k+j, \ \forall j \in \{0, \ldots, N_k-1\},
  \end{aligned}
  \label{eq:P2_mpc}
\end{equation}
where $C_{k+j}$ is defined by \eqref{eq:total_slot_cost}--\eqref{eq:cost_c4}, and the objective function minimizes the cumulative operation cost over the lookahead horizon. Problem \textbf{P2} is an MILP problem that can be solved to global optimality using branch-and-cut algorithms.

Let $\{\bm{u}_{k+j|k}^\star\}_{j=0}^{N_k-1}$ denote the optimal control sequence of \textbf{P2} obtained at slot $k$. In accordance with the receding-horizon control principle, only the first-step decision $\bm{u}_k^\star = \bm{u}_{k|k}^\star$ is dispatched to the physical plant. Because the Dispatch Agent samples the measured plant state $\bm{x}_{k-1}$ at each operational slot, this closed-loop structure rectifies state discrepancies caused by upstream semantic estimation deviations or baseline forecast drift at subsequent steps. Upon completing the operational cycle $\mathcal{T}$, the validated parameter contract $\Theta^\star$, reasoning traces, and dispatch trajectories are archived in the Memory Module. The complete execution procedure of the proposed method is outlined in Algorithm~\ref{alg:HBESdex}.

\begin{algorithm}[!t]
  \small
  \caption{The Proposed Operation Optimization Method}
  \label{alg:HBESdex}
  \SetKwInOut{KwIn}{Input}
  \SetKwInOut{KwOut}{Output}

  \KwIn{Operator request $\omega$, context $\mathcal{C}$, multi-channel historical inputs $\bm{X}^{\mathrm{hist}}$, initial state $\bm{x}_0$.}
  \KwOut{Dispatched trajectory $\{\bm{u}_k^\star\}_{k=1}^{T}$ and updated Memory Module.}

  \textbf{Step 1.} Context retrieval via \eqref{eq:memory_sim} in the Memory Module;\\
  \eIf{$\max_i \mathrm{Sim}(\omega, \omega_i) \ge \tau_{\mathrm{mem}}$}{
    Retrieve matched historical contract $\Theta^\star$ as a warm start;\\
  }{
    \textbf{Step 2.} Invoke Electrical, Thermal, and Hydrogen Expert Agents to infer $\Theta_{\mathrm{E}}^\star$, $\Theta_{\mathrm{T}}^\star$, and $\Theta_{\mathrm{H_2}}^\star$, and audit physical bounds to assemble $\Theta^\star$ as a cold start;\\
  }
  \textbf{Step 3.} Invoke Prediction Agent via \eqref{eq:bilstm_pred} and construct event-aware profiles via \eqref{eq:map_le}--\eqref{eq:map_pv};\\

  \textbf{Step 4.} Execute event-adaptive receding-horizon control;\\
  \For{$k = 1$ \KwTo $T$}{
    Sample measured plant state $\bm{x}_{k-1} = [S_{k-1}^{\mathrm{H_2}}, S_{k-1}^{\mathrm{H}}, S_{k-1}^{\mathrm{gw}}, P_{k-1}^{\mathrm{fc}}, P_{k-1}^{\mathrm{el}}]^{\mathsf{T}}$;\\
    Compute adaptive prediction horizon $N_k$ via \eqref{eq:adaptive_horizon} from $\mathcal{T}_{\mathrm{ev}}$;\\
    Solve MILP problem \textbf{P2} in \eqref{eq:P2_mpc} over lookahead window $\{k, \ldots, k+N_k-1\}$;\\
    Implement first-step decision $\bm{u}_k^\star \leftarrow \bm{u}_{k|k}^\star$ and advance plant states via \eqref{eq:h2_dyn}, \eqref{eq:tst_dyn}, and \eqref{eq:gw_dyn};
  }
  \textbf{Step 5.} Archive $(\omega, \Theta^\star, \{\bm{u}_k^\star\}_{k=1}^{T})$ into the Memory Module;\\
  \Return $\{\bm{u}_k^\star\}_{k=1}^{T}$.
\end{algorithm}

\section{Experimental Design and Results}\label{sec:experiments}

\subsection{Experimental Setup, Physical Plant Configuration, and Baseline Schemes}\label{sec:exp_setup}

To evaluate the operational performance of the proposed method, simulations are conducted based on multi-energy load and available PV power profiles collected from Yulin, Shaanxi, China, located at $38.3^{\circ}\text{N}$ and $109.7^{\circ}\text{E}$, together with regional commercial hydrogen price records\footnote{http://hq.smm.cn/h5/hydrogen-price}. To provide numerical predictive inputs for real-time dispatch, the Prediction Agent utilizes an attention-enhanced BiLSTM network with channel-specialized lookback windows, namely 168~$\text{h}$ for electricity to capture weekly routines, 72~$\text{h}$ for heat to match building thermal inertia, and 24~$\text{h}$ for PV to track diurnal solar geometry. As reported in Table~\ref{tab:forecast_results} in terms of mean absolute error (MAE), normalized MAE (nMAE), and root mean square error (RMSE), the offline forecasting results on a 44-day independent test dataset achieve MAE reductions of 68.52\% for electrical load, 25.59\% for heating demand, and 41.15\% for solar PV generation compared with directly using the previous-day profiles as forecasts.

\begin{table}[!t]
  \small
  \caption{Forecasting performance of the Prediction Agent on the test dataset.}
  \label{tab:forecast_results}
  \centering
  \begin{tabular}{lcccc}
  \toprule
  \textbf{Channel} & \shortstack{\textbf{MAE}\\\textbf{(kW)}} & \shortstack{\textbf{Previous-Day}\\\textbf{MAE (kW)}} & \shortstack{\textbf{RMSE}\\\textbf{(kW)}} & \shortstack{\textbf{nMAE}\\\textbf{(\%)}} \\
  \midrule
  Electricity & 14.10  & 44.80  & 42.79  & 10.36 \\
  Heat        & 218.67 & 293.85 & 323.10 & 13.58 \\
  PV          & 57.64  & 97.94  & 137.71 & 17.33 \\
  \bottomrule
  \end{tabular}
\end{table}

Regarding the temporal setup, the dispatch time step is set to $\Delta\tau = 1\text{ h}$, and the daily scheduling horizon consists of $T = 24$ time slots. Specifically, the 24-hour cycle is discretized into hourly intervals $t \in \mathcal{T} = \{1, 2, \dots, 24\}$, where slot $t$ corresponds to the clock interval $[(t-1)\text{:00}, \, t\text{:00})$. In the Dispatch Agent, the nominal rolling lookahead horizon is set to $N_{\mathrm{base}} = 6\text{ h}$. When an upcoming operational event is detected, this horizon dynamically expands up to $N_{\max} = 12\text{ h}$ across the event window to enable proactive scheduling.

For software and hardware implementation, the Orchestrator, the persistent Memory Module, and the three domain-expert agents are developed in Python 3.11. In particular, the semantic roles employ GPT-5.6 Sol driven by role-specific system prompts and strictly typed JSON schemas for structured parsing. The receding-horizon optimization problems are modeled via PuLP and solved by the open-source COIN-OR branch-and-cut (CBC) solver. All simulations and agent workflows are executed on a workstation equipped with an Intel Core i9-13900K CPU and 64~GB RAM. The physical plant ratings, operating cost coefficients, and algorithmic parameters used throughout the simulations are summarized in Table~\ref{tab:sim_params}, with zero initial power states $P_0^{\mathrm{el}} = P_0^{\mathrm{fc}} = 0.0\text{ kW}$ and zero initial stored heat $S_{\mathrm{init}}^{\mathrm{H}} = 0.0\text{ kWh}$.

\begin{table}[htb]
  \footnotesize
  \setlength{\tabcolsep}{4pt}
  \renewcommand{\arraystretch}{1.02}
  \caption{Key physical, economic, and algorithmic parameters for simulation.}
  \label{tab:sim_params}
  \centering
  \begin{tabular}{lcl}
  \toprule
  \textbf{Symbol} & \textbf{Value} \\
  \midrule
  \multicolumn{2}{l}{\textit{Physical plant parameters}} \\
$P^{\mathrm{el,\max}},\, R^{\mathrm{el}}$      & $1,500.0\text{ kW},\, 800.0\text{ kW/h}$ \\
$e^{\mathrm{el}}$                              & $48.37\text{ kWh/kg}$ \\
$P^{\mathrm{fc,\max}},\, R^{\mathrm{fc}}$      & $2,000.0\text{ kW},\, 1,000.0\text{ kW/h}$ \\
$e^{\mathrm{fc}}$                              & $16.67\text{ kWh/kg}$ \\
$\kappa^{\mathrm{h2e}},\, \eta^{\mathrm{hr}}$   & $1.0,\, 0.70$ \\
$S^{\max},\, S^{\min}$                         & $2,000.0\text{ kg},\, 120.0\text{ kg}$ \\
$S_{\mathrm{init}}^{\mathrm{H_2}},\, B^{\max}$ & $269.64\text{ kg},\, 1,500.0\text{ kg}$ \\
$P^{\mathrm{hp,\max}},\, \beta^{\mathrm{hp}}$  & $470.0\text{ kW},\, 3.0$ \\
$P^{\mathrm{eb,\max}},\, \eta^{\mathrm{eb}}$   & $942.0\text{ kW},\, 0.95$ \\
$S^{\mathrm{H,\max}},\, H^{\max}$              & $1,500.0\text{ kWh},\, 2,000.0\text{ kW}$ \\
$\eta^{\mathrm{ch}}$                           & $0.90$ \\
$\eta^{\mathrm{dis}}$                           & $0.90$ \\
$S_{\mathrm{init}}^{\mathrm{gw}}$                & $5.0 \times 10^{6}\text{ kWh}$ \\
  \midrule
  \multicolumn{2}{l}{\textit{Cost and penalty coefficients}} \\
$c^{\mathrm{pv}},\, c^{\mathrm{fc}},\, c^{\mathrm{el}}$ & $0.025,\, 0.025,\, 0.028\text{ RMB/kWh}$ \\
$c^{\mathrm{hp}},\, c^{\mathrm{eb}},\, c^{\mathrm{hs}}$ & $0.030,\, 0.040,\, 0.013\text{ RMB/kWh}$ \\
$c_t^{\mathrm{H_2}}$                           & $28.93\text{ RMB/kg}$ \\
$c^{\mathrm{curt}}$                            & $0.10\text{ RMB/kWh}$ \\
$c^{\mathrm{E,cut}},\, c^{\mathrm{H,cut}}$     & $25.0\text{ RMB/kWh}$ \\
$c^{\mathrm{H_2,sl}}$                          & $100.0\text{ RMB/kg}$ \\
  \midrule
  \multicolumn{2}{l}{\textit{Algorithmic and temporal settings}} \\
$\Delta\tau,\, T$                              & $1\text{ h},\, 24$ \\
$N_{\mathrm{base}},\, N_{\max}$                & $6\text{ h},\, 12\text{ h}$ \\
$\tau_{\mathrm{mem}}$                          & $0.45$ \\
  \bottomrule
  \end{tabular}
\end{table}

To examine system performance under multi-carrier coupling, equipment unavailability, and market price uncertainty, two representative operational events are formulated as follows.
\begin{itemize}
  \item \textbf{Case~1.} This scenario involves an evening community gathering of 100 attendees spanning 5 hours, during which high-power staging audio and lighting are operated. In addition, the operator specifies a strict mandate requiring zero load shedding for both electricity and heat supply.
  \item \textbf{Case~2.} This scenario combines a scheduled 12-hour daytime maintenance shutdown of the GSHP under severe winter heating conditions with an external supplier notice that the commercial hydrogen purchase price will surge by 80\% starting the day after tomorrow.
\end{itemize}

To evaluate dispatch performance under identical physical parameters, three comparative schemes are established as follows.
\begin{enumerate}
  \item \textbf{Baseline 1, Rule-Based Control.} Known as RBC, this scheme serves as a non-anticipative benchmark widely adopted in practical microgrid engineering \cite{vivas2018review}. It executes real-time energy management based on fixed sequential heuristic priorities without forecast information or semantic comprehension, routing solar PV sequentially to serve base electric load, drive the GSHP, and supply the EL while using the FC to cover residual deficits. Due to the absence of lookahead capability, it cannot pre-charge thermal storage or conduct anticipatory fuel procurement.
  \item \textbf{Baseline 2, Conventional Model Predictive Control.} Known as C-MPC, this scheme serves as a standard numerical predictive benchmark \cite{oldewurtel2012mpc}. It employs the same attention-enhanced BiLSTM forecasting model and executes a fixed 6-hour receding-horizon MPC, but lacks semantic event perception. Consequently, it schedules dispatch solely for routine baseline profiles and responds to unexpected disruptions only after real-time physical state deviations are observed.
  \item \textbf{The Proposed Method, HBESdex.} This scheme represents the complete autonomous agentic framework integrating cognitive semantic perception, baseline forecasting, and event-adaptive receding-horizon control. The Domain Expert Agents parse natural-language announcements into structured operational parameters to fuse with baseline forecasts, while the Dispatch Agent dynamically extends the lookahead horizon within $N_k \in [6, 12]\text{ h}$ to coordinate proactive thermal pre-charging, green hydrogen conversion, and fuel procurement under closed-loop feedback.
\end{enumerate}

System performance is evaluated using total operating cost, net hydrogen procurement, unserved energy $U_c$, and hourly supply reliability $R_c$ for $c \in \{\mathrm{E}, \mathrm{H}\}$, which are defined as
\begin{gather}
  U_c = \sum_{t=1}^{T} L_t^{c,\mathrm{cut}}\Delta\tau,\qquad c\in\{\mathrm{E},\mathrm{H}\},\label{eq:unserved_metric}\\
  R_c = \frac{1}{T}\sum_{t=1}^{T}\mathbf{1}\!\left(L_t^{c,\mathrm{cut}} = 0\right)\times 100\%,\qquad c\in\{\mathrm{E},\mathrm{H}\},\label{eq:reliability_metric}
\end{gather}
where $\mathbf{1}(\cdot)$ denotes the indicator function returning $1$ if the condition inside holds and $0$ otherwise.

\subsection{Experiment 1: Comparison of Dispatch Schemes}\label{sec:exp1_macro}

\begin{figure*}[htb]
  \centering
  \subfigure[Total cost in Case 1.]{%
    \includegraphics[width=0.37\textwidth]{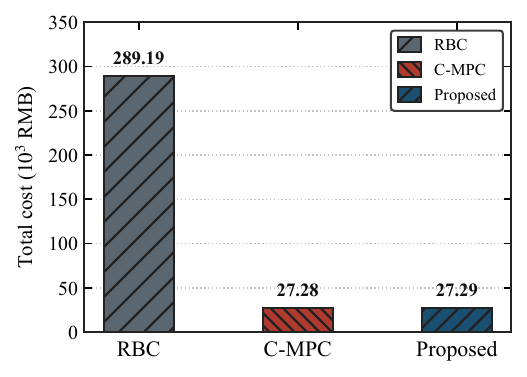}%
    \label{fig:case1_cost}%
  }
  \subfigure[Unserved energy in Case 1.]{%
    \includegraphics[width=0.37\textwidth]{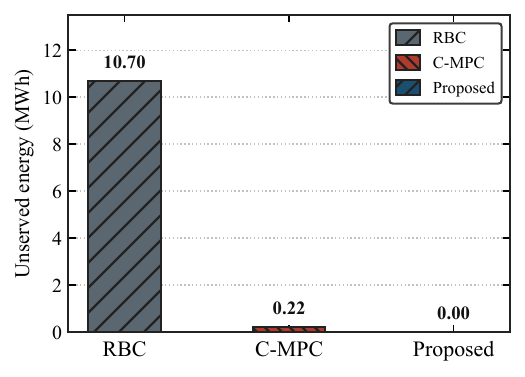}%
    \label{fig:case1_shortfall}%
  }\\
  \subfigure[Total cost in Case 2.]{%
    \includegraphics[width=0.37\textwidth]{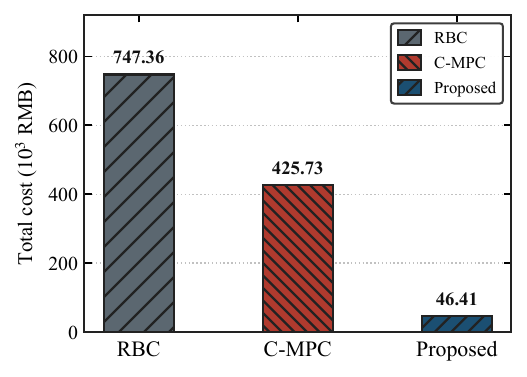}%
    \label{fig:case2_cost}%
  }
  \subfigure[Unserved energy in Case 2.]{%
    \includegraphics[width=0.37\textwidth]{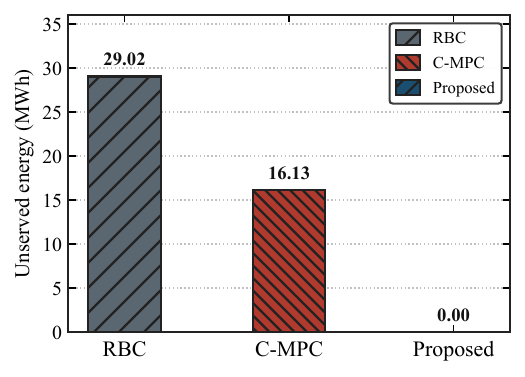}%
    \label{fig:case2_shortfall}%
  }
  \caption{Performance comparison across RBC, C-MPC, and HBESdex.}
  \label{fig:schemes_comparison}
\end{figure*}

To evaluate the effectiveness of the proposed method, Fig.~\ref{fig:schemes_comparison} compares the quantitative performance of RBC, C-MPC, and the proposed method in Case~1 and Case~2. Under routine conditions, all schemes receive the same baseline hydrogen amount of $705.76\text{ kg}$ at the initial time $t=0$, and the unit load shedding penalty coefficients $c^{\mathrm{E,cut}}$ and $c^{\mathrm{H,cut}}$ are set to $25\text{ RMB/kWh}$.

In Case~1, the evening party leads to a substantial surge in electrical load. As shown in Figs.~\ref{fig:schemes_comparison}(a)--(b), RBC lacks predictive capability and yields a high total operating cost of $289.19\text{ kRMB}$ with $10.70\text{ MWh}$ of unserved energy. For C-MPC, receding-horizon optimization reduces the total cost to $27.28\text{ kRMB}$. However, because C-MPC cannot anticipate the upcoming party, it orders only the routine fuel quota. Consequently, the FC is forced to curtail output during 22:00--24:00 to prevent violating the $120.0\text{ kg}$ safety reserve floor, resulting in $220.5\text{ kWh}$ of unserved electricity and an electrical reliability $R_{\mathrm{E}}$ of $91.7\%$. In contrast, the proposed method semantically perceives the evening gathering at 00:00 and proactively orders $896.65\text{ kg}$ of hydrogen. As a result, it achieves $0.0\text{ kWh}$ load shedding with $100\%$ reliability at a comparable daily operating cost of $27.29\text{ kRMB}$ while preserving a $300.17\text{ kg}$ end-of-day hydrogen reserve.

In Case~2, the microgrid experiences compound disruptions consisting of a 12-hour GSHP outage and an 80\% hydrogen price surge. As illustrated in Figs.~\ref{fig:schemes_comparison}(c)--(d), RBC suffers from severe heating shortages with a total shortfall of $29.02\text{ MWh}$, resulting in a high cost of $747.36\text{ kRMB}$. Because C-MPC relies solely on real-time feedback without semantic foresight, the FC operates at maximum capacity to compensate for the lost heat, which depletes the hydrogen storage by 15:00 and leads to $16.13\text{ MWh}$ of unserved energy, a thermal reliability $R_{\mathrm{H}}$ of $45.8\%$, and a total cost of $425.73\text{ kRMB}$. Conversely, the proposed method perceives the maintenance and price announcements in advance. By coordinating early-morning thermal pre-charging and procuring a full tube trailer of $1,500.0\text{ kg}$ before the price surge, the proposed method guarantees 100\% supply reliability across all hours while reducing the total operating cost to $46.41\text{ kRMB}$, achieving an 89.1\% cost reduction compared with C-MPC.

\subsection{Experiment 2: Key Proactive Actions and Multi-Energy Coordination}\label{sec:exp2_actions}

\begin{figure}[htb]
  \centering
  \includegraphics[width=0.45\textwidth]{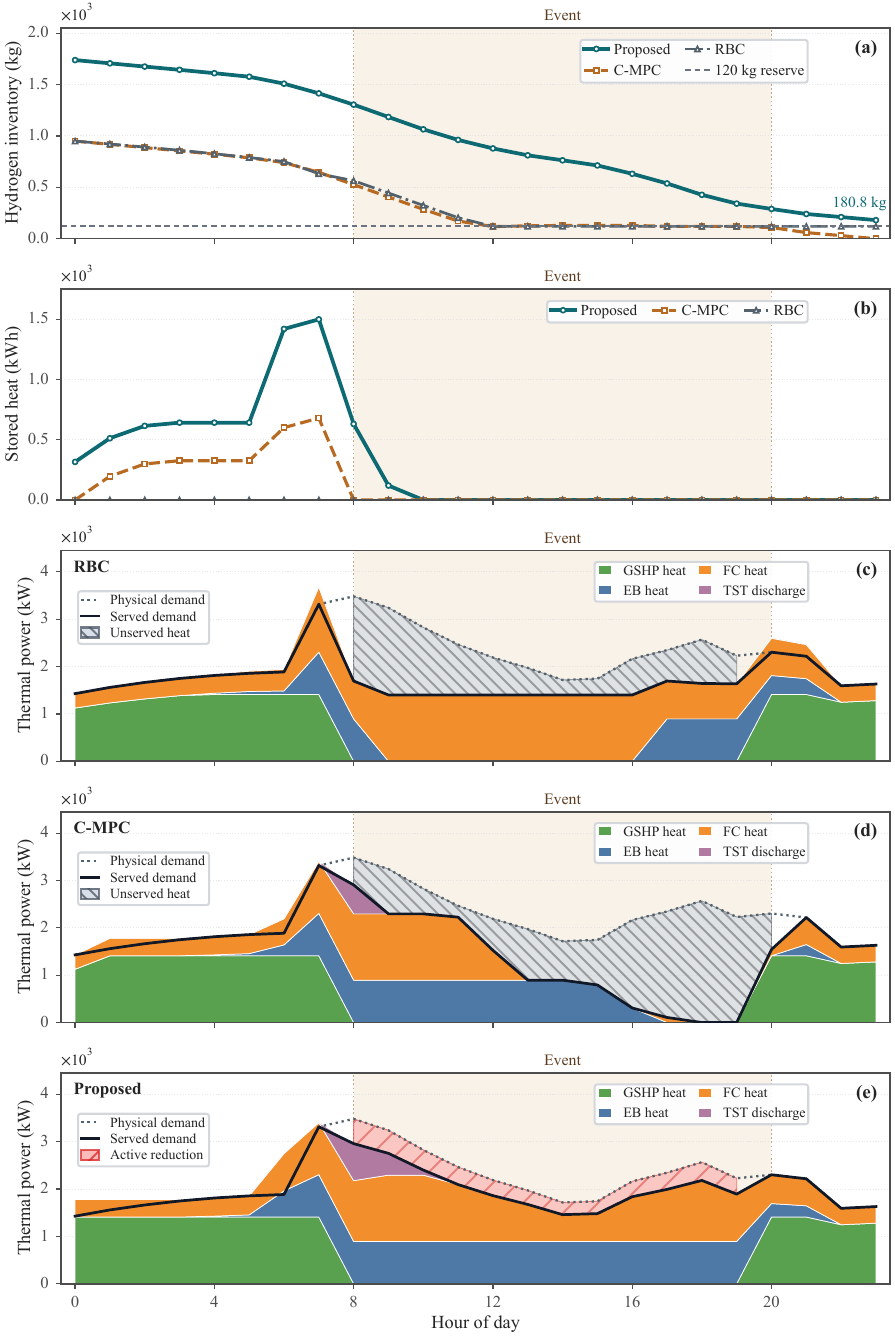}
  \caption{Key proactive actions and multi-energy dispatch dynamics in Case~2.}
  \label{fig:exp2_case2_joint_reserve}
\end{figure}

Fig.~\ref{fig:exp2_case2_joint_reserve} shows the hourly dispatch dynamics in Case~2. In Fig.~\ref{fig:exp2_case2_joint_reserve}(a), the proposed method buys hydrogen early at the low price and finishes the day with a $180.8\text{ kg}$ reserve, whereas C-MPC and RBC order only the baseline quota, hitting the $120.0\text{ kg}$ floor at 12:00 and leaving C-MPC depleted by 23:00. In Fig.~\ref{fig:exp2_case2_joint_reserve}(b), the proposed method pre-charges the TST to $1,500\text{ kWh}$ between 00:00 and 07:00, whereas C-MPC stores only $680.3\text{ kWh}$ and empties it at 08:00, and RBC stores no heat. During the 08:00--20:00 GSHP outage, RBC in Fig.~\ref{fig:exp2_case2_joint_reserve}(c) and C-MPC in Fig.~\ref{fig:exp2_case2_joint_reserve}(d) curtail served demand below physical demand as fuel and thermal reserves run out, resulting in unserved heat of $14.01\text{ MWh}$ and $15.46\text{ MWh}$, respectively. Conversely, in Fig.~\ref{fig:exp2_case2_joint_reserve}(e), the proposed method dispatches the EB at $894.9\text{ kW}$, the FC up to $1,400\text{ kW}$, and TST discharge up to $781.8\text{ kW}$, while applying the authorized 15\% comfort relaxation $\delta_t^{\mathrm{H}}$ to reduce served demand by $4.34\text{ MWh}$ with zero unserved heat $L_t^{\mathrm{H,cut}}$.

\subsection{Experiment 3: Cognitive Reasoning Trace, Cyber-Physical Audit, and Memory Archival}\label{sec:exp3_reasoning}

\begin{figure}[htb]
  \centering
  \includegraphics[width=0.45\textwidth]{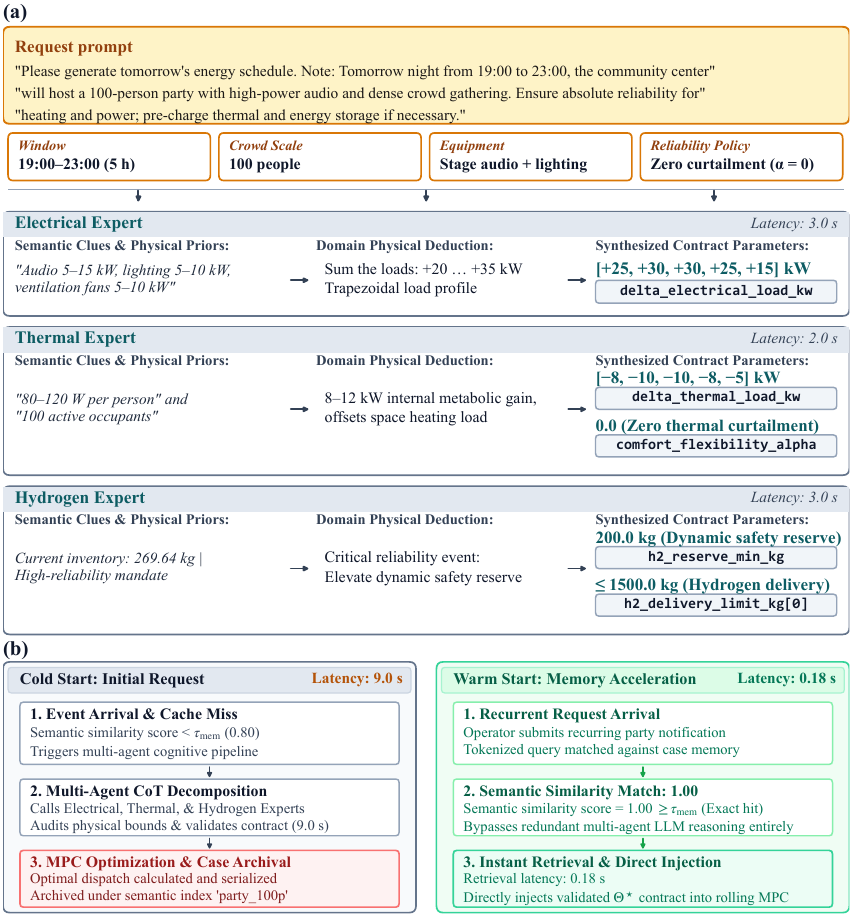}
  \caption{CoT reasoning trace and memory acceleration in Case~1. (a) Domain-expert CoT derivations from the operator prompt to synthesized mathematical contract parameters. (b) Latency and workflow comparison between cold-start reasoning and warm-start memory retrieval.}
  \label{fig:exp3_contract_trace}
\end{figure}

Fig.~\ref{fig:exp3_contract_trace} illustrates the multi-agent chain-of-thought (CoT) reasoning trace for Case~1. In Fig.~\ref{fig:exp3_contract_trace}(a), the Orchestrator first extracts four semantic slots from the unstructured request, including the time window, crowd scale, equipment loads, and reliability policy. Guided by these clues, the Electrical Expert Agent utilizes staging equipment priors to quantify the incremental electrical demand as $\Delta L_t^{\mathrm{E}} = [+25, +30, +30, +25, +15]\text{ kW}$. Meanwhile, rather than assuming an increase in all energy loads, the Thermal Expert Agent identifies that 100 active occupants emit sensible metabolic heat at $80\text{--}120\text{ W}$ per person, which acts as an internal heat gain that offsets space heating demand and yields a negative perturbation profile $\Delta L_t^{\mathrm{H}} = [-8, -10, -10, -8, -5]\text{ kW}$ with zero comfort curtailment. In parallel, the Hydrogen Expert Agent assesses fuel security under the strict reliability mandate, elevating the dynamic safety reserve from $120\text{ kg}$ to $200\text{ kg}$ and authorizing an initial bulk hydrogen delivery of up to $1,500\text{ kg}$. Furthermore, Fig.~\ref{fig:exp3_contract_trace}(b) compares the operational latency between cold-start execution and warm-start retrieval. When a novel request arrives under a cold start, the proposed method executes full multi-agent decomposition and boundary validation within $9.0\text{ s}$ and archives the verified contract into the Memory Module. When a recurrent event occurs under a warm start, the Memory Module detects an exact match with a similarity score of $1.00$ and retrieves the cached contract in $0.18\text{ s}$, bypassing redundant LLM inferences.

\subsection{Experiment 4: Sensitivity and Fault-Tolerance to LLM Prediction Errors}\label{sec:exp4_robustness}

To evaluate the adaptability of the proposed method across commercial LLMs with varying reasoning capabilities, this experiment examines closed-loop dispatch performance under upstream cognitive estimation drifts. Specifically, multiplicative estimation errors $\Delta_{\text{error}} \in \{-20\%, -10\%, 0\%, +10\%, +20\%\}$ are injected into the validated contract parameters to produce the perturbed electrical load offset $\tilde{\Delta L}_t^{\mathrm{E}}$, thermal load offset $\tilde{\Delta L}_t^{\mathrm{H}}$, and hydrogen reserve floor $\tilde{\underline{S}}_t^{\mathrm{H_2}}$ as
\begin{gather}
  \tilde{\Delta L}_t^{\mathrm{E}} = (1 + \Delta_{\text{error}})\,\Delta L_t^{\mathrm{E}}, \label{eq:exp4_perturb_e} \\
  \tilde{\Delta L}_t^{\mathrm{H}} = (1 - \Delta_{\text{error}})\,\Delta L_t^{\mathrm{H}}, \label{eq:exp4_perturb_h} \\
  \tilde{\underline{S}}_t^{\mathrm{H_2}} = (1 + \Delta_{\text{error}})\,\underline{S}_t^{\mathrm{H_2}}. \label{eq:exp4_perturb_h2}
\end{gather}

\begin{figure*}[htb]
  \centering
  \includegraphics[width=0.82\textwidth]{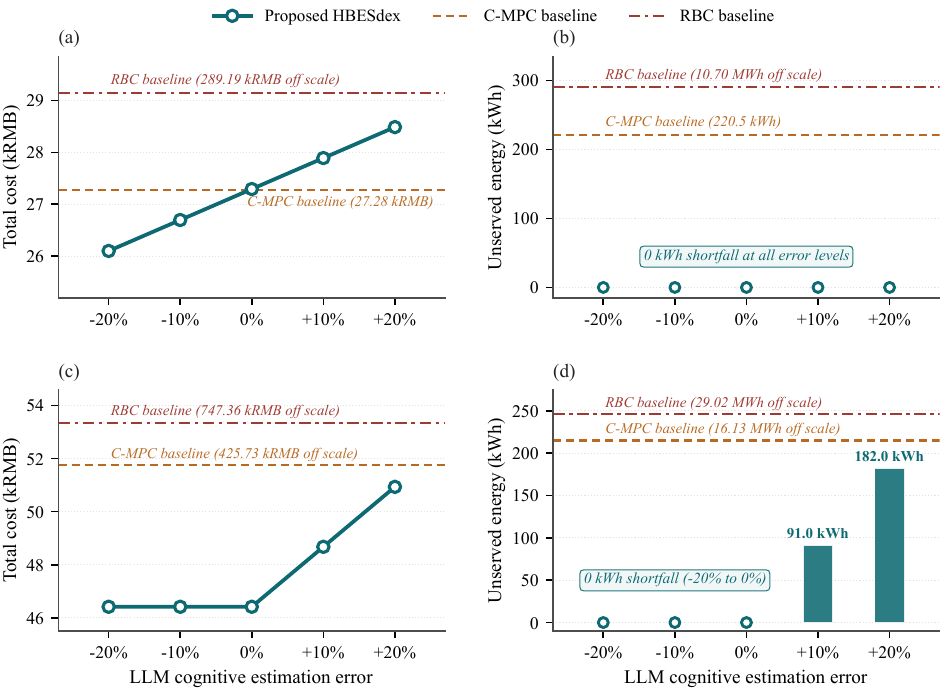}
  \caption{Performance benchmark under LLM estimation errors ($\pm 20\%$): daily total cost and unserved energy in Case~1 (a)--(b) and Case~2 (c)--(d).}
  \label{fig:exp4_four_panels}
\end{figure*}

The sensitivity response curves and performance benchmarks are shown in Fig.~\ref{fig:exp4_four_panels}. In Case~1, the proposed method maintains robust performance across all cognitive error levels, as shown in Fig.~\ref{fig:exp4_four_panels}(a)--(b). As $\Delta_{\text{error}}$ shifts from $-20\%$ to $+20\%$, the daily total cost increases smoothly from $26.10\text{ kRMB}$ to $28.49\text{ kRMB}$, representing a bounded variation of $\pm 4.4\%$. Across this entire error range, the unserved energy remains zero, ensuring $100.0\%$ supply reliability, whereas C-MPC incurs $27.28\text{ kRMB}$ with an unserved load of $220.5\text{ kWh}$. Because the lower-level MPC closed loop dynamically compensates for real-time power deviations, cognitive errors in Case~1 primarily adjust the day-ahead fuel procurement volume without compromising supply reliability.

In Case~2, Fig.~\ref{fig:exp4_four_panels}(c)--(d) illustrate the system performance under the compounding GSHP outage and hydrogen price surge. When $\Delta_{\text{error}}$ ranges from $-20\%$ to $0\%$, the daily total cost remains constant at $46.41\text{ kRMB}$ with zero unserved energy, because proactive semantic reasoning procures the maximum day-ahead hydrogen capacity of $1,500\text{ kg}$ to hedge against the upcoming price spike. At $+10\%$ and $+20\%$ errors, overestimating building comfort flexibility leads to minor thermal shortfalls of $91.0\text{ kWh}$ and $182.0\text{ kWh}$ and raises the total cost to $48.67\text{ kRMB}$ and $50.93\text{ kRMB}$, while still preserving multi-energy reliabilities of $99.8\%$ and $99.6\%$, respectively. In contrast, C-MPC and RBC suffer $16.13\text{ MWh}$ and $29.02\text{ MWh}$ of unserved energy, leading to total costs of $425.73\text{ kRMB}$ and $747.36\text{ kRMB}$, respectively.

\section{Conclusion}\label{sec:conclusion}
This paper studied the event-driven operation optimization problem of an off-grid HBES under unstructured natural-language event announcements and physical safety constraints. To avoid manual parameter translation while preserving operational feasibility, an autonomous agentic framework named HBESdex was proposed. In the proposed method, a cognitive Orchestrator retrieved or inferred event parameters via a Memory Module and three domain-expert LLM agents, audited them against physical plant limits, fused them with baseline forecasts from a Prediction Agent, and dispatched the system through an event-adaptive MPC Dispatch Agent. Two operational events were evaluated on multi-energy data from Yulin, Shaanxi, China. In the evening-gathering case, the proposed method eliminated the $220.5\text{ kWh}$ of unserved electricity left by C-MPC at a comparable daily operating cost ($27.29\text{ kRMB}$ versus $27.28\text{ kRMB}$) while preserving a higher terminal hydrogen reserve. In the compound case combining a GSHP outage and a hydrogen price surge, the proposed method eliminated the $16.13\text{ MWh}$ energy deficit of C-MPC and reduced the daily cost from $425.73\text{ kRMB}$ to $46.41\text{ kRMB}$, achieving an 89.1\% cost reduction. Event-adaptive horizon expansion and warm-start memory retrieval, which reduced recurrent event handling latency from $9.0\text{ s}$ to $0.18\text{ s}$, while closed-loop dispatch maintained zero unserved energy for estimation errors across $-20\%$ to $+20\%$ in Case~1 and $-20\%$ to $0\%$ in Case~2 and preserved $99.8\%$ and $99.6\%$ supply reliability under $+10\%$ and $+20\%$ errors, respectively.

\section*{Acknowledgements}
This work was supported in part by the National Natural Science Foundation of China under Grant 62192751 and Grant 62233010, and in part by the Natural Science Foundation of Jiangsu Province under Grant BK20261970.

\end{document}